\documentclass[aps,pra,showpacs,twoside,twocolumn,longbibliography,10pt]{revtex4-2}
\usepackage[colorlinks=true, citecolor=red, urlcolor=blue ]{hyperref}
\usepackage{epsfig,newlfont,amssymb,amsfonts,amsmath,bm,subfigure,palatino,mathtools,amsthm,braket,times,soul,enumitem,color}
\usepackage[normalem]{ulem}
\newcommand{\stkout}[1]{\ifmmode\text{\sout{\ensuremath{#1}}}\else\sout{#1}\fi}
\usepackage[english]{babel}
\usepackage[utf8]{inputenc}
\usepackage{array}
\usepackage{xcolor}
\usepackage{graphics}

\usepackage{amsthm}
\usepackage{verbatim}
\usepackage{bbm}
\usepackage{wrapfig}
\usepackage{makecell}
\usepackage{tikz}
\usetikzlibrary{arrows.meta, decorations.pathreplacing, calc, shapes.geometric}

\usepackage{orcidlink}

\usepackage{hyphenat}
    \usepackage{amsmath}

\newlength\figureheight 
\newlength\figurewidth

\begin{document}

\title{Dimer stability and enhanced sensing in long-range XXZ ladders}

\title{Dimer stability and enhanced sensing with varying long-range parameter of XXZ ladders}

\author{Paranjoy Chaki}
\author{Sayan Mondal}
\author{Ujjwal Sen}
\author{Debraj Rakshit}
\affiliation{Harish-Chandra Research Institute, Chhatnag Road, Jhunsi, Prayagraj  211 019, India\\
Homi Bhabha National Institute, Training School Complex, Anushakti Nagar, Mumbai
400 094, India}


\begin{abstract}
The stability of spin-singlets, a fundamental resource for quantum information processing, against competing many-body interactions is of considerable interest. Here we investigate how long-range exchange interactions along the legs of a spin-$1/2$ XXZ ladder affect the stability of rung singlets. 
We employ complementary diagnostics, including the rung-singlet and ferromagnetic order parameters, multipartite entanglement, and fidelity susceptibility, to probe the
phase boundary between the rung-dimer and ferromagnetic phases and perform finite-size scaling analysis. We find that with an increase in interaction range, the ferromagnetic phase is preferred in exchange for the rung-dimer phase. Furthermore, the approach of the transition point to the thermodynamic limit reveals a distinct odd-even dichotomy
in the number of rungs.  In addition to this, we also evaluate the ground-state quantum Fisher information for estimating the anisotropy parameter of the Hamiltonian and demonstrate enhanced sensing at the phase-transition point. Moreover, we find that long-range interaction can enhance the sensitivity of the ground state to the variation of these parameters, resulting in an enhanced sensing in the long-range regime. Thus, our results identify interaction range as a way to control both phase boundaries and the sensing capabilities of quantum spin ladders.
\end{abstract}


\maketitle
\section{Introduction}


Spin dimers provides a simple realization of entangled pairs in  quantum many-body systems. Recent advances in the preparation and manipulation of
singlets in quantum simulating platforms~\cite{Dai2016, Zhu2025} emphasize their relevance to quantum technologies.
since the entangled pairs are a fundamental resource for quantum information processing. Interacting spin dimers also give rise to exotic many-body quantum phenomena, such as the Bose--Einstein condensation of triplet excitations \cite{Regg2003}, the emergence of unconventional quantum phases, e.g., valence-bond solids, resonating-valence-bond spin liquids \cite{PhysRevB.41.9323, Nature.464.199, RepProgPhys.80.016502, Dagotto1996}, rich topological orders~\cite{Kim2000, Liu2012}, and have also been argued to play a central role in high-temperature superconductivity~\cite{Dagotto1992, Dagotto1996}. It is thus interesting to understand the collective behavior when local spin dimers are subjected to interaction within a many-body environment in a controlled manner. 

The geometry of spin ladders provides a natural setting for hosting such dimers. In the limiting situation of vanishing leg exchange, the ground state is trivially a product of rung singlets. In this limit, although the rungs are independently maximally entangled rung dimers, the system as a whole has no genuine multiparty entanglement. Coupling the singlets along the legs and tuning the coupling strengths provides a means for modifying the characters of these rung singlets and achieving genuine multiparty entanglement. The ground state phase diagram of the short-range spin-$1/2$ two-legged ladders has been extensively investigated \cite{Dagotto1996,XXZ_1, XXZ_2,Adelhardt2023}. In addition, several experimental realizations of ladder systems have been reported in Refs~\cite{Scholl2022,Hong2014,Blosser2019,Zhu2022}. Of particular interest is the stability of the rung-singlet phase against competing interactions that favor magnetic
ordering~\cite{Carr2010, Sachdev2011, Dutta2015}. The quantum phase transitions are accompanied by qualitative changes in the ground state correlation and entanglement properties \cite{XXZ_2, Ren2010}. Apart from that, the spin ladders exhibit a remarkable odd-even dichotomy, wherein the two-dimensional limit is approached along two distinct routes, depending upon the number of legs being even or odd \cite{Dagotto1996,Roy2016}.

A natural question that arises in this context is how the stability of the rung-dimer phase is affected when exchange
interactions along the legs extend beyond nearest neighbors. This question lies at the heart of the present investigation. Long-range interactions arise naturally in a variety of
quantum many-body systems, including the quantum simulating platforms, such as Rydberg atom arrays and trapped-ion systems~\cite{Britton2012,Chen2023,Defenu2023}. Long-range interactions can substantially modify ground-state correlations and entanglement, thereby reshaping the phase diagram of quantum many-body systems with nearest-neighbor interactions. It is therefore natural to ask how the range of exchange interactions along the legs influences
the competition between different quantum phases and entanglement structure in spin ladders, in general, and the stability of the rung-dimer phase, in particular. A related question from a quantum metrological perspective is whether tuning the interaction range can enhance the sensitivity of the ground state to the variations in the Hamiltonian parameters.


In this work, we investigate how the range of exchange interactions along the legs affects the phase boundary between the ferromagnetic and rung-dimer phases. We employ the rung-singlet and ferromagnetic order parameters, genuine multipartite entanglement, and fidelity susceptibility for diagnosing the transition. All three diagnostics provide a coherent picture and reveal that increasing interaction range increasingly favors the ferromagnetic phase at the expense of the rung-dimer phase. Furthermore, the finite-size scaling of the transition point exhibits a pronounced odd-even dichotomy { with distinct scaling exponents for even and odd numbers of rungs, despite convergence to a common thermodynamic limit}. Moreover, long-range interactions enrich the physics of strongly correlated quantum systems by modifying ground-state correlations, entanglement, and quantum critical behavior~\cite{Koffel2012,Fraxanet2021,Chen2023,Defenu2023,Paul2026}, while offering new opportunities for emerging quantum technologies
~\cite{Long_range_heat_engine,QM_batter,Yousefjani_2023, PhysRevA.111.042628}. In this work, we  investigate the metrological advantages due to the long-range exchange. QMB critical sensors exploit quantum phase transitions (QPTs) of various kinds for high-precision parameter estimation~\cite{Agarwal_2025, ghosh2026, 18jh-9zc4, Montenegro_2025, PhysRevA.109.L030601, Debnath2026, Invernizzi2008, Sarkar2022}. Through a finite-size analysis, we show that the quantum Fisher information (QFI) for estimating the anisotropy parameter scales superlinearly with system size at the ferromagnetic–dimer phase transition. The scaling exponent increases with the interaction range, indicating a long-range-induced metrological advantage.



%
The remaining paper is organized as follows. In Sec.~\ref{Sec2}, we introduce the Hamiltonian corresponding to the two-legged long-range spin ladder  with anisotropic Heisenberg interactions. In Sec.~\ref{Sec3}, introduce the diagnostics, the order parameters, and the quantifier of genuine multiparty entanglement and fidelity susceptibility for investigating the shifting phase boundary and the stability of the rung dimers. In Sec.~\ref{Sec4}, we present the metrological analysis by computing QFI and study the sensing performance in the presence of the long-range exchange. Finally, in Sec.~\ref{Sec5}, we present our concluding remarks.
\vspace{-0.74cm}
\section{Model}
\begin{figure}[t!]
    \includegraphics[width=8.0001cm, keepaspectratio]{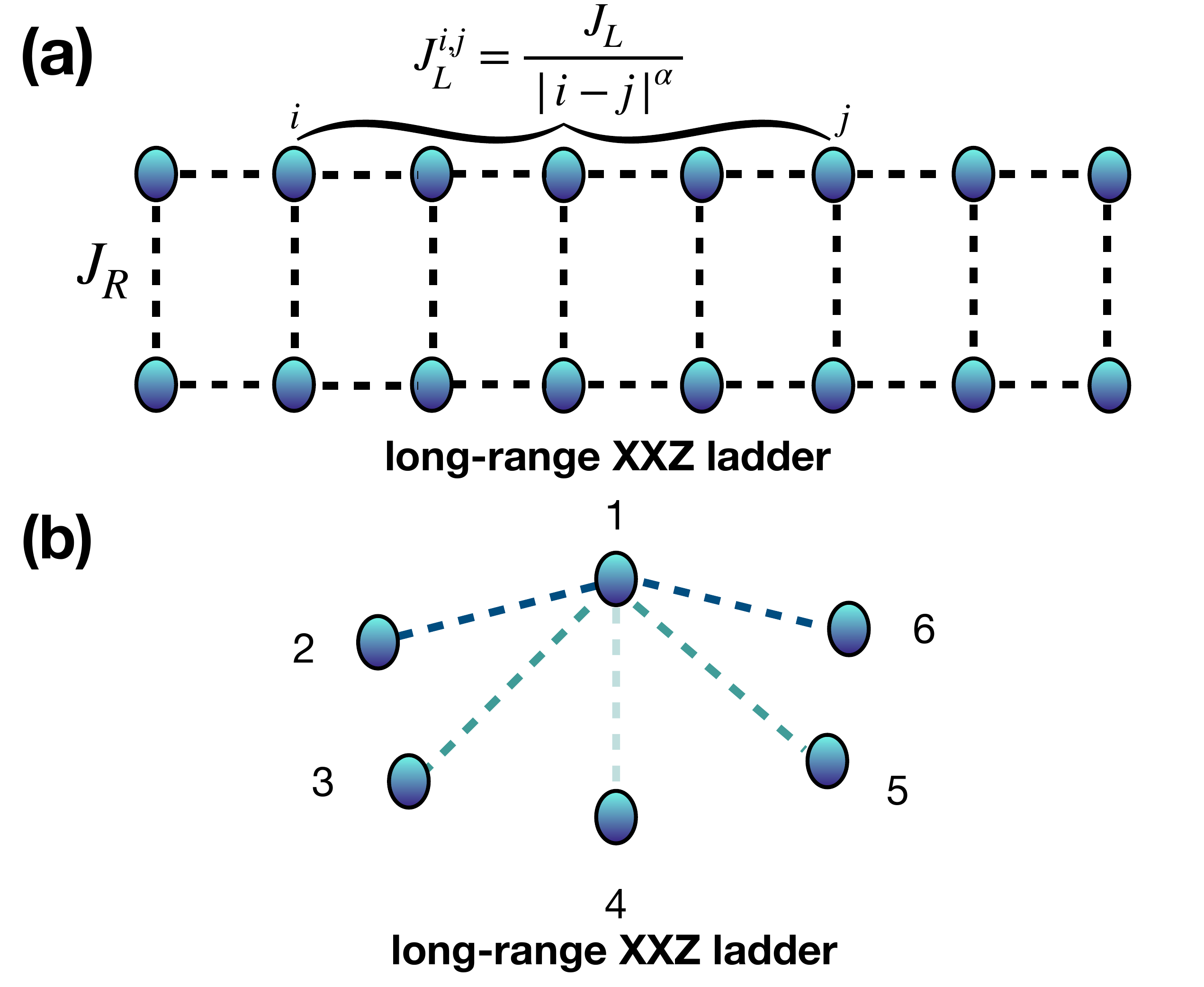}
    \caption{{\color{black}\textbf{Schematic diagram of long-range XXZ ladder.}  Panel~(a) presents a pictorial depiction of the long-range XXZ ladder where the interaction between rungs is given by $J_R$, while the qubits along legs experience long-range power-law interaction denoted by $J^{i,j}_L$ between the $i$-th and $j$-th qubits. Panel (b) depicts the interaction strengths among the qubits in a single leg of a six-rung ladder with  periodic boundary conditions, such that the $1$ and $6$ qubits are connected. Due to the long-range effect, the qubit pair $\{1,2\}$ and $\{1,3\}$ have the same interaction strengths with $\{1,6\}$ and $\{1,5\}$ respectively.   
    The interaction strength between $1$ and $2$ is higher than that between $1$ and $3$, which in turn is higher than that between \(1\) and \(4\),
    and we have represented stronger interaction strengths with darker shades.
    }}
    \label{Schm_xxz_ladder}
\end{figure}

\label{Sec2}
{\color{black} In this work, we investigate a long-range spin-1/2 XXZ ladder with two legs.  We consider a tunable power-law
exchange along the leg. The corresponding Hamiltonian is given by  $H=H_L+H_R$, where 
\begin{equation}\label{Eq_1}
\begin{aligned}
H_{L}
&=
\sum_{\gamma=1}^{2}
\sum_{1\leq i<j\leq L/2}
J_{L}^{i,j}
\left(
S_{i,\gamma}^{x}S_{j,\gamma}^{x}
+
S_{i,\gamma}^{y}S_{j,\gamma}^{y}
+
\Delta S_{i,\gamma}^{z}S_{j,\gamma}^{z}
\right), \\
H_{R}
&=
\sum_{1\leq i\leq L/2}
J_{R}
\left(
S_{i,1}^{x}S_{i,2}^{x}
+
S_{i,1}^{y}S_{i,2}^{y}
+
\Delta S_{i,1}^{z}S_{i,2}^{z}
\right).
\end{aligned}
\end{equation}
Here, $H_L$ and $H_R$ accounts for the contributions due the exchange interactions along the legs and across the rungs, respectively. $S^k_{i,\gamma}$ are the spin-1/2 operators, where $k\in\{x,y,z\}$.  The long-range interaction between leg qubits is manifested in form of a tunable power-law interaction, such that with $J_{L}^{i,j}=
\frac{J_L}{r_{ij}^{\alpha}}$, where $r_{ij}
= \min\left(|i-j|, \frac{L}{2}-|i-j|\right)$. {$J_L$ and $J_R$ fixes the units of exchange interactions along the legs and rungs, respectively. In the  limits of decoupled-leg ($J_R=0$) and vanishing anisotropy $(\Delta=0)$, positive (negative) $J_L$ favors ferromagnetic (ferromagnetic) ordering 
along each leg.} 

The power-law exponent $\alpha$ controls the interaction profile. At $\alpha \rightarrow \infty$ the model converges to the nearest neighbor XXZ ladder. The system is effectively short-ranged for $\alpha > 3$, where as it is  genuinely long-ranged for $\alpha<1$. The crossover regime, $1<\alpha<3$, is generally termed as the quasi-long-range regime. We consider periodic boundary conditions in both the legs (see the schematic diagram in Fig.~\ref{Schm_xxz_ladder}). } 
\begin{figure*}
\includegraphics[width=18.001cm, keepaspectratio]{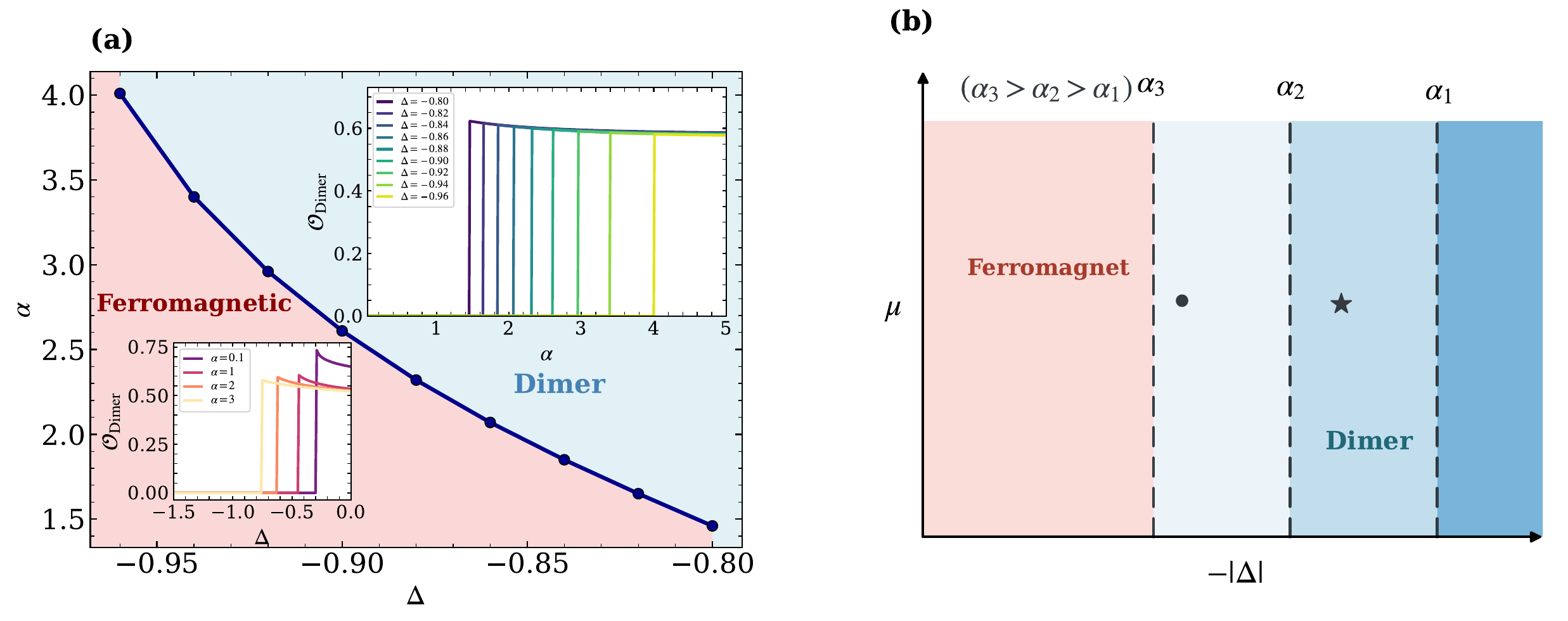}
    \caption{{\color{black}\textbf{Shifting phase boundary under long-range exchange along leg.} Panel (a) shows the critical decay exponent $\alpha_c$ as a function of the anisotropy parameter $\Delta$, demonstrating that $\alpha_c$ increases as $\Delta$ approaches $-1$ from a higher value. The upper-right inset shows the variation of the dimer order parameter, $\mathcal{O}_{\text{Dimer}}$, with the long-range interaction parameter $\alpha$ for $\Delta=-0.96,-0.94,\ldots,-0.80$. Each curve corresponds to a different value of $\Delta$. The onset of a nonzero dimer order parameter identifies the transition between the ferromagnetic and dimer phases. The lower-left inset shows $\mathcal{O}_{\text{Dimer}}$ as a function of $\Delta$ for $\alpha=3,2,1,$ and $0.1$. All results in panel (a) are obtained for $\mu=J_R/J_L=1$. Panel (b) presents a schematic phase diagram of the ferromagnetic and dimer phases, illustrating how their phase boundary shifts with $\alpha$. The horizontal axis represents the anisotropy parameter $\Delta$, while the vertical axis denotes the coupling ratio $\mu$. It shows two points; one is denoted by a circular dot, and the other is by a star. The three phase boundaries correspond to three $\alpha$ values, viz., $\alpha_1,\alpha_2$ and $\alpha_3$, where ($\alpha_3>\alpha_2>\alpha_1$). From the figure it is depicted that in the case of $\alpha_3$, the dot point and star remain in the dimer phase; as we increase the long-range parameter by decreasing $\alpha_2$, the phase boundary moves towards the right, and the ferromagnetic phase becomes extended, and the dot point lies in the ferromagnetic phase, although the star point remains in the dimer phase. The further increment of long-range interaction at $\alpha_1$, the more the phase boundary shifts to the right side, and both the dot and star come inside the ferromagnetic phase. It is to be noted that while for ease of representation, the boundaries between ferromagnetic and dimer phases - for different \(\alpha\)-values - are shown as exactly vertical, they are not completely so, as would become clear later in the paper.}}
    \label{Fig_2}
\end{figure*}

{\color{black}
\section{Rung dimers: Shifting phase boundary with long-range exchange}
\label{Sec3}

The XXZ ladder with only nearest-neighbor interaction contains a rich phase diagram containing a total of seven different phases~\cite{XXZ_1,XXZ_2}. It hosts exotic phases, such as rung-dimer, Haldane phase, gapless $XY$, and magnetically ordered phases. In this work, we confine our interest in the regime,  $\mu=J_R/J_L>0$ and $\Delta<0$. In this regime, $J_L \to 0$, $J_R>0$, the singlet is the ground state of the isolated rungs for $\Delta=0$, while in the limit $\Delta \gg 1$ the exchance effect in the $xy$-plane becomes negligible, suggesting a $z$-polarized ground state. The competition between a finite $J_L$ and $\Delta$ is manifested in the form of a phase transition that occurs at $\Delta=-1$ in the thermodynamic limit. 
This motivates us to examine the stability of the rung singlets when $J_L$ as the leg exchange is extended to finite distances via the power-law interaction profile under consideration. We compute the rung-averaged singlet weight, a order parameter that distinguishes the rung-dimer phase from others, for tracing the phase boundary. We perform finite-size analysis and examine how this boundary shifts as the decay exponent $\alpha$ is continuously tuned in between the two ends of the effective interaction range covering both, short- to long-ranged ladders.

\subsection{Rung-singlet order parameter}
We introduce the dimer phase order parameter for tracking the phase boundary. In an ideal-limit limit ($J_L=0$), the rungs are independent and has a singlet ground
state as, 
\begin{equation}
    |s_i\rangle
    =
    \frac{1}{\sqrt{2}}
    \left(
    |\uparrow_{i,1}\downarrow_{i,2}\rangle
    -
    |\downarrow_{i,1}\uparrow_{i,2}\rangle
    \right).
\end{equation}
Away from the ideal limit, i.e., at finite $J_L$, the rung-dimerization is estimated via the expectation value of the singlet projector,
\begin{equation}
    P_i^{(s)}
    =
    |s_i\rangle\langle s_i|
    =
    \frac{1}{4}
    -
    \mathbf{S}_{i,1}\cdot\mathbf{S}_{i,2}.
\end{equation}
The order parameter of the dimer phase is defined as the averaged over value over all the rung projectors, $P_i^{(s)}$, and is given by
\begin{equation}
\mathcal{O}_{\mathrm{Dimer}}
=
\frac{1}{L}\sum_{i=1}^{L}
\left\langle P_i^{(s)}\right\rangle
=
\frac{1}{L}\sum_{i=1}^{L}
\left(
\frac{1}{4}
-
\left\langle
\mathbf{S}_{i,1}\cdot\mathbf{S}_{i,2}
\right\rangle
\right).
\end{equation}
The rung-dimer phase is marked by a finite value of the  order parameter, $\mathcal{O}_{\mathrm{Dimer}}$.

\subsubsection{Long-range effects on $\mathcal{O}_{\text{Dimer}}$}
Figure~2(a) displays how the decay exponent $\alpha$ affects the
rung-singlet weight at $\mu=1$, which corresponds to $J_L=J_R=1$ for a fixed $\Delta$. In the upper-right inset of Fig.~\ref{Fig_2}, we plot $\mathcal{O}_{\text{Dimer}}$ as a function of $\alpha$ for a range of fixed $\Delta$ values, starting from $\Delta=-0.80$ to a value approaching negative unity. In this range of $\Delta$, comparatively small values of $\alpha$ support the ferromagnetic phase and corresponds to vanishingly small $\mathcal{O}_{\text{Dimer}}$. $\mathcal{O}_{\text{Dimer}}$ remains so upto a transition point $\alpha_c$, beyond which a sharp increment of $\mathcal{O}_{\text{Dimer}}$ to a finite value is noticed, indicating the onset of the rung-dimer phase for $\alpha> \alpha_c$. The transition value $\alpha_c$ depends upon the anisotropy, $\alpha_c=\alpha_c(\Delta)$. We find that the transition point $\alpha_c$ increases with decreasing $\Delta$. Thus, closer to $\Delta=-1$,
the rungs develop finite $\mathcal{O}_{\text{Dimer}}$ only when the leg exchange decays more rapidly with distance. For a comparison, as mentioned before, for the nearest-neighbor case, which corresponds to $\alpha \to \infty$, the ferromagnetic to rung-dimer phase transition is known to occur exactly at $\Delta=-1$.

In the lower-left inset of Fig.~\ref{Fig_2}(a) we demonstrate  the complementary situation, where we plot $\mathcal{O}_{\text{Dimer}}$ as a function of $\Delta$ for fixed values of the decay exponent, viz., $\alpha=3,2,1,0.1$. Similar trends as before can be noticed: for a given $\alpha$, $\mathcal{O}_{\text{Dimer}}$ is vanishingly small at high $\Delta$ values and remains so until a crossover value $\Delta_c$, beyond which a sudden jump to a finite value occurs, which indicates the system's entrance in the rung-dimer phase. With the decreasing value of $\alpha$, the transition point $\Delta_c$ shifts towards a higher  value,  and thus clearly demonstrating how the transition point shifts with the long-range parameter $\alpha$.

In the main figure of Fig.~\ref{Fig_2}(a), we plot $\alpha_c$ as a function of $\Delta$ at $\mu=1$, showing the shift of the transition point with anisotropy. $\alpha_c$ increases nonlinearly as $\Delta$ approaches $-1$ from a higher value. Since $\mathcal{O}_{\text{Dimer}}$ is finite  for $\alpha>\alpha_c$, the increase in $\alpha_c$ implies that the coupling along the leg must decay more rapidly for the rungs to retain their
singlet character at more negative $\Delta$.  To have a clearer understanding,  panel (b) of Fig.~\ref{Fig_2} schematically  illustrates this shift of the phase boundary. 

\begin{figure}[t!]
\includegraphics[width=8.8001cm, keepaspectratio]{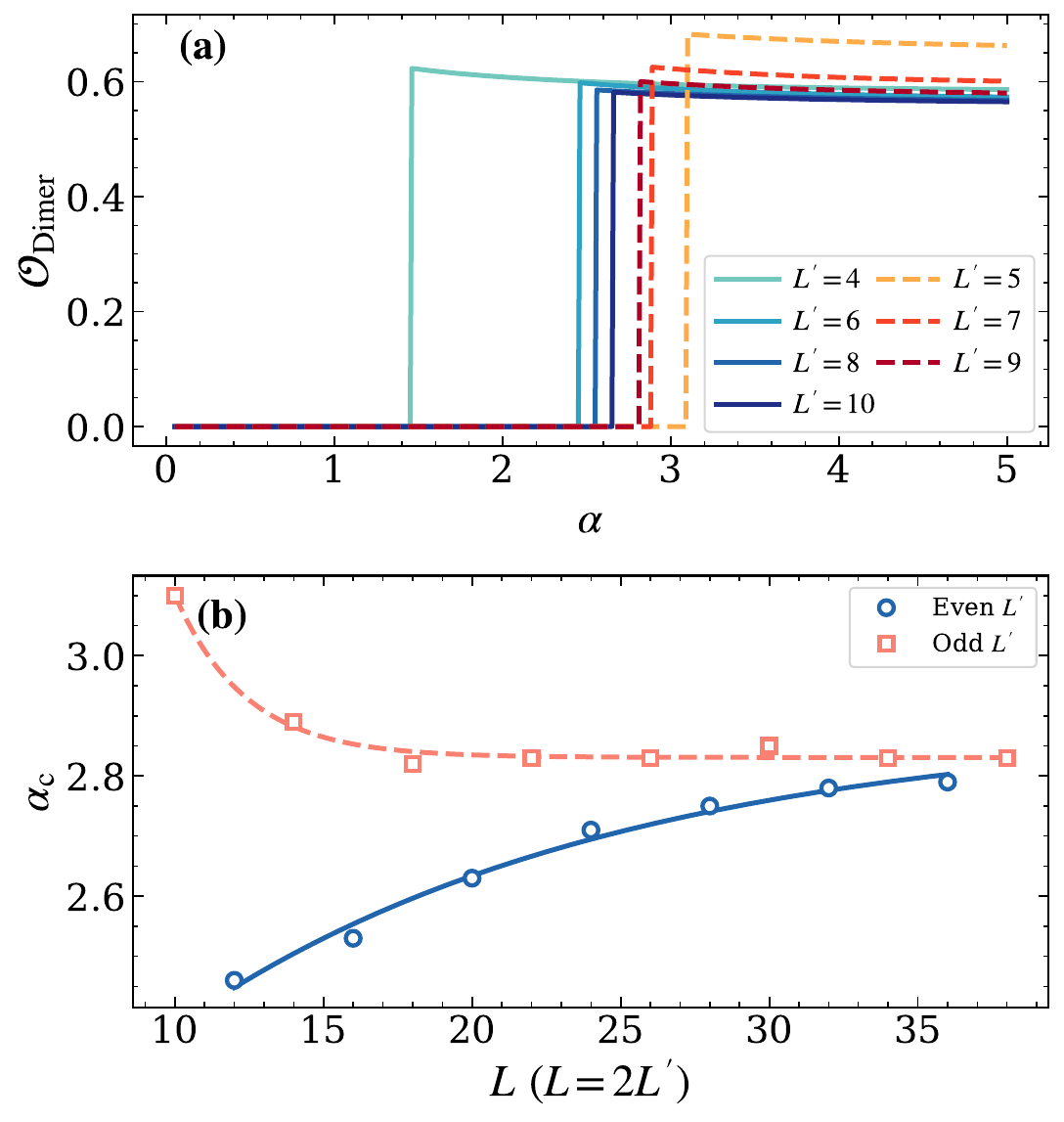}
    \caption{\textbf{Behavior of $\alpha_c$ with odd and even rung numbers.} Panel (a) shows $\mathcal{O}_{\mathrm{Dimer}}$ versus $\alpha$ for odd and even numbers of rungs, represented by red and blue curves, respectively. Panel (b) shows $\alpha_c$ versus $L$, where $L=2L'$. Red squares and blue circles correspond to odd and even numbers of rungs, respectively, while the solid and dashed lines of the same colors represent the corresponding fits. In both panels, $\Delta=-0.8$, $\mu=1$, and $J_L=1$. }
    \label{Fig_4}
\end{figure}
\subsubsection{Odd-even dichotomy via finite-size scaling}
We now examine how the transition  depends upon the system size, which is proportional to the number of rungs, $L'=L/2$. We plot $\mathcal{O}_{\text{Dimer}}$ as a function of $\alpha$ for different system sizes. We present an exemplary case, for which the Hamiltonian's parameters are chosen as $\Delta=-0.8$ and $\mu=1$. With increasing rung the system approaches an asymptotic value. However, the system does so in a qualitatively different manner, depending upon the rung number is even or odd.  Even- or odd-rung systems displays an alternating behavior: as illustrated in the Fig.~(\ref{Fig_4}), the $\alpha_c$ decreases decreases with increasing system sizes for odd-runged systems $(L'=5,7,9)$, while the situation is opposite in the case of even system sizes $(L'=4, 6,8, 10)$, where the transition point, $\alpha_c$, moves towards a higher value with an increase of the rung numbers. Thus the odd-even number dependence on the behavior of the transition point reflects  a odd-even dichotomy in the systems. 

In Fig.~(\ref{Fig_3}), We plot $\alpha_c$ with system size $L$ plot that accounts for both, odd and even rung numbers. The blue circular markers correspond to the even rung numbers, and the orange square markers correspond to the odd system size. The dashed orange and smooth blue curve corresponds to the fitted curves for odd and even rung numbers. The fitting equations are given by 
\begin{equation}
    \alpha_c=A\exp(-2BL)+C,
\end{equation}
where $A$, $B$, $C$ are the fitting parameters, which differs for odd and even rung sizes. The parameters corresponding to odd and even rungs are found as,
\begin{table}[ht]
\centering
\begin{tabular}{|c|c|c|c|}
\hline
 & $A$ & $B$ & $C$ \\ \hline
Odd  & $17.28$ & $0.415$ & $2.886$  \\ \hline
Even & $-1.00$ &  $0.069$  & $2.830$ \\ \hline
\end{tabular}
\caption{The fitting parameters $A$, $B$ and $C$ corresponding to odd and even rung numbers.}
\end{table}
The odd- and even-rung sequences approach the same fitted asymptotic
value, $C \sim 2.8$, as $L \to \infty$, but follow different
finite-size trends: while $\alpha_c(L)$ decreases toward $C$ for odd numbers of rungs, it increases toward $C$ for even numbers of rungs. Noticeably, such distinct behavior depending on whether the system size is odd or even, with the differences vanishing in the thermodynamic limit, commonly referred to as an odd–even dichotomy, has been investigated and reported in earlier works that includes spin-ladder systems ~\cite{Deschner2013, Giampaolo2019}, where properties such as spin gap~\cite{White1994}, entanglement entropy~\cite{Roy2019}, multipartite entanglement~\cite{Dhar2013, Roy2016}.

\begin{figure}[t!]
\includegraphics[width=7cm, keepaspectratio]{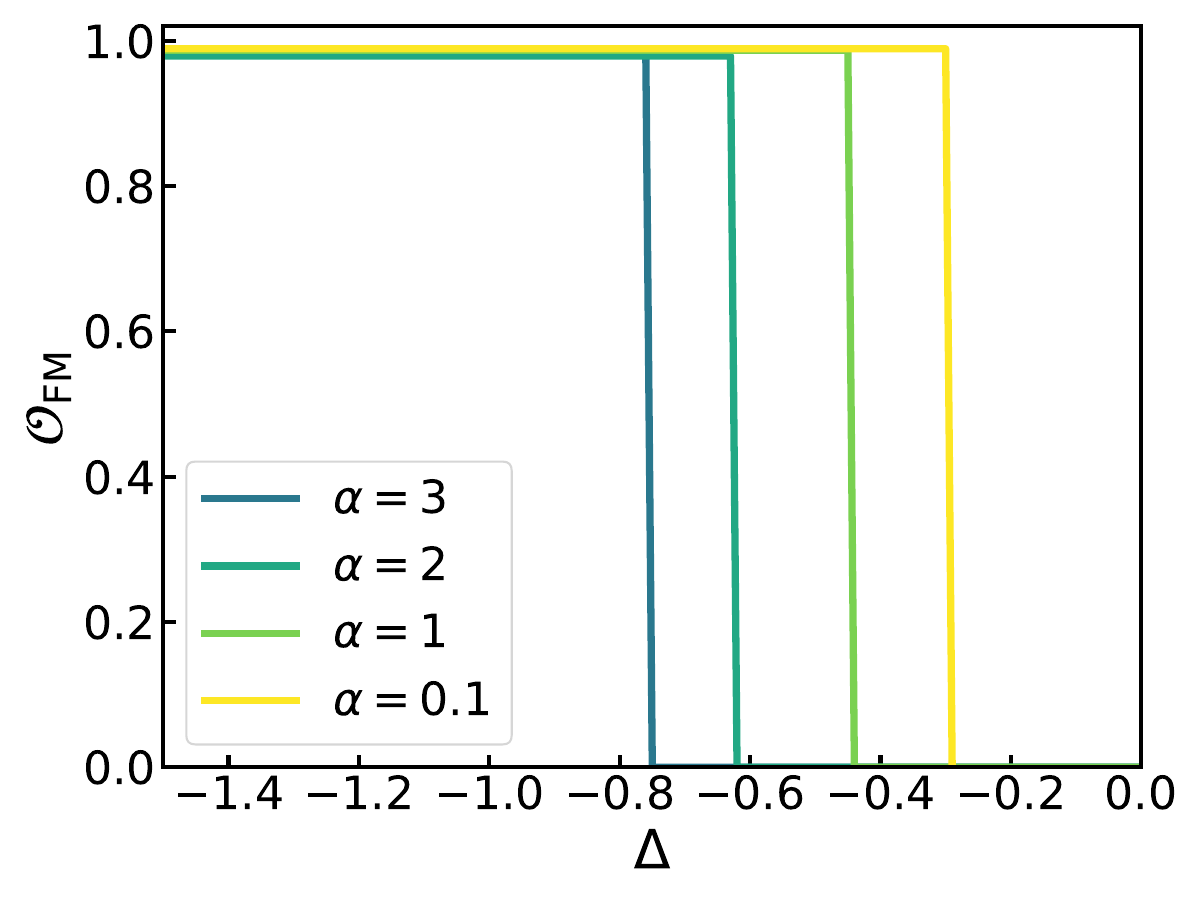}
    \caption{\textbf{Behavior of the ferromagnetic order parameter with long-range interaction parameter.} 
The ferromagnetic order parameter, $\mathcal{O}_{\mathrm{FM}}$, 
is plotted as a function of the anisotropy parameter, $\Delta$, 
for different values of the long-range interaction strength, 
$\alpha=3,\,2,\,1$, and $0.1$. The abrupt drop in 
$\mathcal{O}_{\mathrm{FM}}$ from unity (approximately) to zero 
marks the transition from the ferromagnetic phase to a 
Dimer phase. The transition point shifts towards 
higher values of $\Delta$ with decreasing $\alpha$. }
    \label{Fig_44}
\end{figure}
{\subsection{Order parameter of ferromagnetic phase}}
{
The ferromagnetic (FM) phase of a spin ladder is characterized by the parallel alignment of spins along both the legs and the rungs of the ladder, resulting in a nonvanishing magnetization in the ground state. To characterize this phase, we introduce a ferromagnetic order parameter based on the total magnetization of the system. For a spin ladder consisting of $L$ spins, with $L/2$ spins on each leg, the total magnetization operator along the $z$-direction is given by}
\begin{equation}
   { \hat{M}_z = \hat{M}_1 + \hat{M}_2
    = \sum_{i=1}^{L}\sigma_i^z,}
\end{equation}
{where $\hat{M}_1$ and $\hat{M}_2$ denote the magnetization operators associated with the first and second legs, respectively. The ferromagnetic order parameter is then defined as}
\begin{equation}
    {\mathcal{O}_{\mathrm{FM}}
    = \frac{1}{N^2}
    \left\langle
    \left(\hat{M}_1+\hat{M}_2\right)^2
    \right\rangle,}
    \label{eq:FM_order_parameter}
\end{equation}
{where the expectation value is evaluated with respect to the ground state of the system. Note that at the ferromagnetic phase $\mathcal{O}_{\mathrm{FM}}\approx1$.} 

{In Fig.~\ref{Fig_44}, we investigate the behavior of the ferromagnetic order parameter, $\mathcal{O}_{\mathrm{FM}}$, as a function of the anisotropy parameter, $\Delta$, for different values of long-range interaction strength, $\alpha$. We observe that for sufficiently negative values of $\Delta$, the order parameter remains close to unity, indicating the presence of ferromagnetic ordering in the ground state. As $\Delta$ increases, $\mathcal{O}_{\mathrm{FM}}$ exhibits a sudden drop to zero at a critical value, $\Delta_c$, marking the disappearance of ferromagnetic ordering. The abrupt change in the order parameter suggests quantum phase transition.}

{Interestingly, the critical value of the anisotropy parameter depends strongly on the relative rung interaction strength. In particular, with decreasing $\alpha$, the critical point shifts towards higher values of $\Delta$. Consequently, the ferromagnetic phase extends over a wider range of the anisotropy parameter for smaller values of $\alpha$. This observation indicates that decreasing the relative rung interaction strength favors the stability of the ferromagnetic phase at the expense of the rung-dimer phase. It is worth noting that the transition point identified by the ferromagnetic order parameter, $\mathcal{O}_{\mathrm{FM}}$, in Fig.~\ref{Fig_4} coincides exactly with that obtained from the rung-singlet order parameter for all considered $\alpha$, as shown in the left inset of Fig.~\ref{Fig_2} (a). This clearly indicates that no new phase emerges in the presence of long-range interactions. Instead, the phase boundary shifts toward higher values of the anisotropy parameter, leading to the gradual melting of the dimer phase.}
Note that in the ferromagnetic phase, the ground state is twofold 
degenerate, with the two degenerate states given by  
$\ket{0}^{\otimes L}$ and $\ket{1}^{\otimes L}$. These are the fully polarized in opposite directions along the $z$ axis. Consequently, 
any normalized superposition of these two states, 
$\sqrt{\tilde{\alpha}}\ket{0}^{\otimes L} + 
\sqrt{1-\tilde{\alpha}}\ket{1}^{\otimes L}$, with $0\leq\tilde{\alpha}\leq 1$, 
also constitutes a ground state and is characterized by the 
ferromagnetic order parameter $\mathcal{O}_{\text{FM}}\approx 1$.

\subsection{Genuine multipartite entanglement}
\begin{figure}
\includegraphics[width=\linewidth 
, keepaspectratio]
{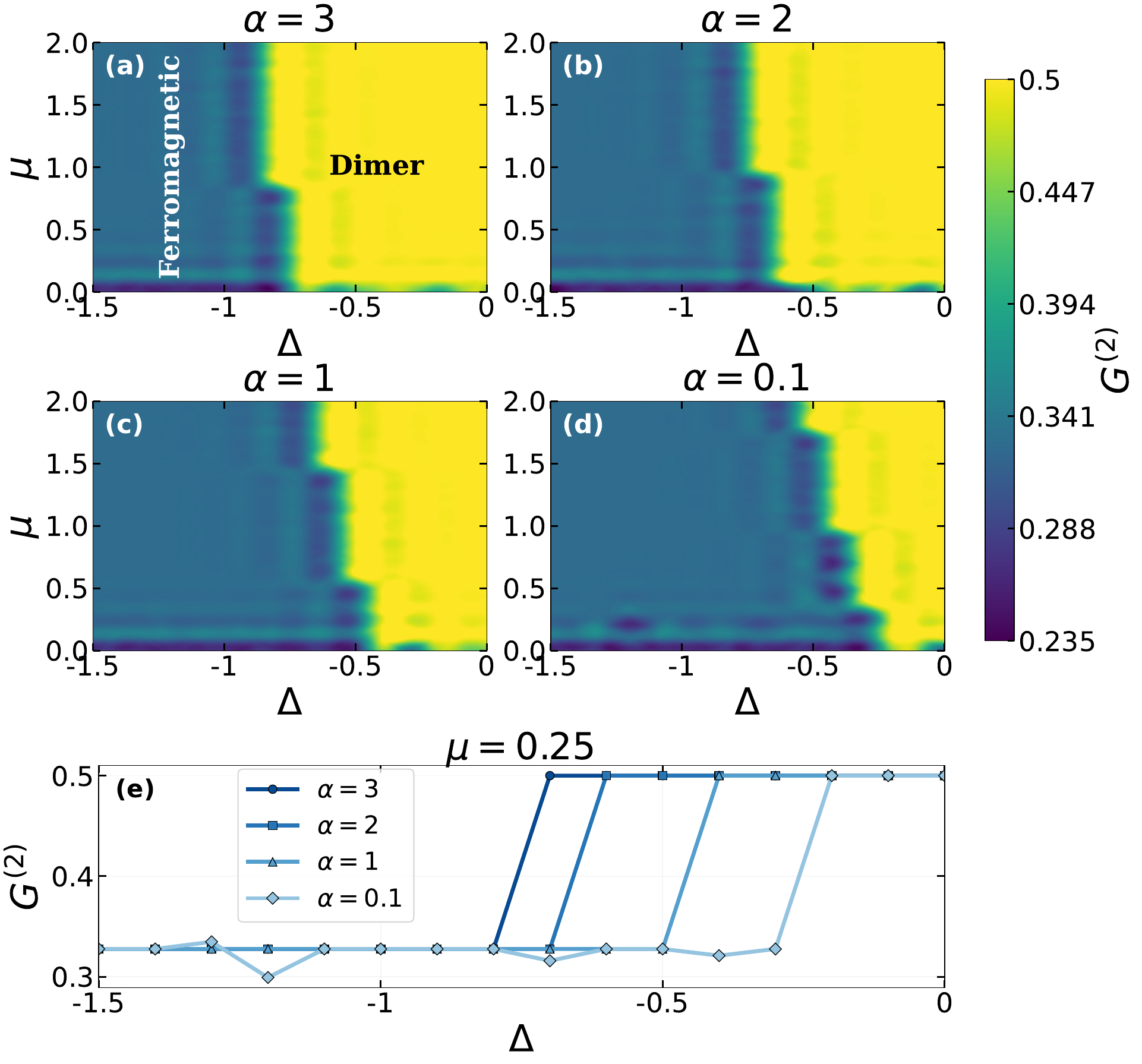}
    \caption{\textbf{Detection of movement of phase boundary by genuine multipartite entanglement.} Panels (a)–(d) show the behavior of the generalized geometric measure (GGM), $G^{(2)}$, for $\alpha=3,2,1,$ and $0.1$, respectively. Panel (e) presents $G^{(2)}$ as a function of $\Delta$ for different $\alpha$ at $\mu=0.25$. The four curves are distinguished by sequential shades of blue, as indicated in the legend. In all the plots 
    we consider $L=14$ and $J_L=1$.}
    \label{Fig_3}
\end{figure}

The dimer phase order parameter ($\mathcal{O}_{\text{Dimer}}$) reveals how the leg exchange affects the stability of the rung-dimers. In the limit of $J_L \to 0$, the ground state in the rung-dimer regime is a product of singlets. Then, although the rungs are individually maximally entangled, the system as a whole is not entangled in every bipartition cuts, and thus, the system is not genuinely multiparty entangled in this limit. At $J_L$ is extended over finite distances, it is easy to to envision, for example, the generation of quantum correlations along the legs, albeit at an expense of the the entanglemet content of the rungs, or non-vanishing entanglement between different rungs, while retaining a sufficient singlet character. Thus, it is interesting to understand how does this change manifest itself in the entanglement of the ladder as a whole? We are particularly interested to understand if any arbitrary cut remains entangled with the rest, and thus, if the system is genuinely entangled as a whole. If so, then what is the structure of such entanglement in the $\mu-\Delta$ plane? One of the faithful measures of genuine multipartite entanglement for pure states has been proposed via generalized geometric measure (GGM)~\cite{GGM_1,GGM_2,GM_2,GM_3,GM_31,GM_4,GM_5,GM_6}, and has been employed for understanding multiparty entanglement properties in spin ladders \cite{XXZ_2, Sadhukhan2017, Dhar2013PRL, Mishra2016, SinghaRoy2018, SinghaRoy2017PRB}.

A state is said to be a genuinely multiparty entangled state if it is entangled in all possible bipartitions. GGM is a distance-based measure, which is basically the minimum distance from a given $L$ site pure state $\ket{\psi}$ to the set of all non-genuinely multipartite entangled states and is defined as,
\begin{equation}
  G = 1 - \Lambda_{\max}^{2}\left(\lvert\psi\rangle\right),  \end{equation}
where $\Lambda_{\text{max}}(\ket{\psi})$ is the maximum fidelity between the
given state $\ket{\psi}$ and the set of non-genuinely multiparty entangled states. The expression of GGM can be expressed in terms of the Schmidt coefficient and is given by
\begin{equation}\label{9}
G
=
1-\max_{\ell}
\left\{
\lambda_{\ell,L-\ell}^{\,2}
\right\},
\tag{9}
\end{equation}
where $\lambda_{\ell,L-\ell}$ is the maximal Schmidt coefficient for the bipartition $\ell:L-\ell$ of the chain of size $L$. The expression in Eq.~\eqref{9} deals with two maximizations; one is over the smidth number, and the other is over all possible bipartitions.

\subsubsection{Approximate GGM}
We examine the genuine multipartite entanglement of the ground state. Exact computation of the GGM in large suystems is, however, notrivial due to the substantial increase in the number of bipartitions with incresing system size, $L$, which grows as, $\sum_{r=1}^{L} \binom{L}{r}$, along with the hurdle of exponential growth of the Hilbert space with increasing number of parties.

Since the number of bipartitions grows exponentially with $L$, we
restrict the optimization to cuts that separate one or two spins from
the rest of the ladder. This gives the approximate GGM \cite{Mishra2016},
\begin{equation}
    G^{(2)} = 1-\max\!\left\{
    \lambda_{1,L-1}^{2},\,\lambda_{2,L-2}^{2}
    \right\}.
    \label{ggm_approx}
\end{equation}
The restricted quantity $G^{(2)}$ is itself an entanglement monotone for
pure states. Restricting the maximization also gives
$G^{(2)}\geq G$, with equality whenever a one-spin or two-spin cut
attains the maximum in Eq.~\eqref{9}. For the small
ladders and parameter values tested, we verified that an  equality between $G$ and $G^{(2)}$ exactly holds to numerical precision by optimizing over all bipartitions. We
conjecture that the equality persists for larger ladders in the
regime studied here and use $G^{(2)}$ to track the variation of
multipartite entanglement across the rung-dimer boundary.

\subsubsection{Long-range effects on $G^{(2)}$}
In panels Fig.~{\ref{Fig_4}}(a-d), we present the projection plots of $G^{(2)}$ on the two-dimensional surface spanned by $\mu$ (along the vertical axis) and $\Delta$ (along the horizontal axis) for different long-range parameters $\alpha=3, 2, 1, 0.1$, respectively, for $L=14$. From all the panels we can note that when $\Delta$ is sufficiently small, the ground state has a comparatively low value of GGM, $G^{(2)}$, than the region where $\Delta$ is high. One can note that, at a fixed value of $\mu$, increasing $\Delta$ across the phase transition the phase boundary of ferromagnetic to dimer phases results in a sharp rise in $G^{(2)}$.
At the same time, the phase boundary gradually shifts towards a higher (a less negative) value of $\Delta$ as $\alpha$ decreases, i.e., as the range of interaction increases.

This feature can be understood further prominently along the cuts with fixed $\mu$.
In Fig.~\ref{Fig_4}(e), where we show $G^{(2)}$ as a function of $\Delta$ for $\mu=0.25$ and various decay exponent of the leg-exchange, $\alpha=3,2,1,0.1$.
Interestingly, irrespective of the interaction range, $\alpha$, $G^{(2)}$ is characterized via a sharp rise from a comparatively low value of approximately $0.33$ to a plateau  with higher value of nearly $0.5$ upon crossing the phase boundary. Although the plateau value remains independent of $\alpha$, the effect of the interaction range is reflected in the shift of the phase boundary: with the increase of long-range interaction (decrease of $\alpha$), the value of $\Delta$, where the abrupt change of GGM value occurs, moves towards a higher or less-negative value of $\alpha$. $G^{(2)}$, thus, provides a complementary picture of the shifting phase boundary with interaction range, which is consistent with our understandings from the study of $\mathcal{O}_{\mathrm{Dimer}}$ in the previous section. Note that the numerical analysis is performed for a specific choice 
of ground state among all possible superpositions of 
$\ket{0}^{\otimes L}$ and $\ket{1}^{\otimes L}$, where $\tilde{\alpha}$ is chosen as $0.33$ upto numerical precission second decimal place. 
Although the zero-temperature thermal state would be a natural 
choice, it corresponds to a mixed state owing to the ground-state 
degeneracy. Since the GGM, in its pure-state formulation, does not 
quantify genuine multipartite entanglement in mixed states, 
we refrain from considering the zero-temperature thermal state 
in our analysis. 

\subsection{Fidelity susceptibility}
The parameter, \(\theta\), is  encoded in the parameter-dependent many-body eigenstate \(\ket{\psi_\theta}\), which we consider as the ground state of the Hamiltonian.e The information encoded in 
\(\ket{\psi_\theta}\) can be quantified by comparing it with the neighboring state corresponding to a slightly shifted parameter, which can be quantified via the overlapping amplitude between the ground state
wave functions at $\theta$ and at $\theta+\delta\theta$, represented by \(\ket{\psi_{\theta+\delta\theta}}\), where $\delta\theta$ accounts for the small shift. We fidelity amplitude is given by,
\begin{equation}
    \mathcal{F}(\theta,\delta\theta)
    =
    \left|
    \braket{\psi_\theta|\psi_{\theta+\delta\theta}}
    \right|.
\end{equation}
For an infinitesimal parameter displacement, the fidelity can be expanded as
\begin{equation}
    \mathcal{L}(\theta,\delta\theta)
    =
    1-\frac{1}{2}\chi_Q(\theta)(\delta\theta)^2
    +\mathcal{O}\!\left[(\delta\theta)^3\right],
\end{equation}
where \(\chi_Q(\theta)\) denotes the fidelity susceptibility. Equivalently,
\begin{equation}
    \chi_Q(\theta)
    =
    -\left.
    \frac{\partial^2\mathcal{L}(\theta,\delta\theta)}
    {\partial(\delta\theta)^2}
    \right|_{\delta\theta=0}.
    \label{eq:fidelity_susceptibility}
\end{equation}
The fidelity susceptibility has been demonstrated as a useful to tool for detecting QPTs phase~\cite{Zanardi2006ground,You2007fidelity,Zhou2008fidelity}.

\begin{figure}[t!]
\includegraphics[width=8.8001cm, keepaspectratio]{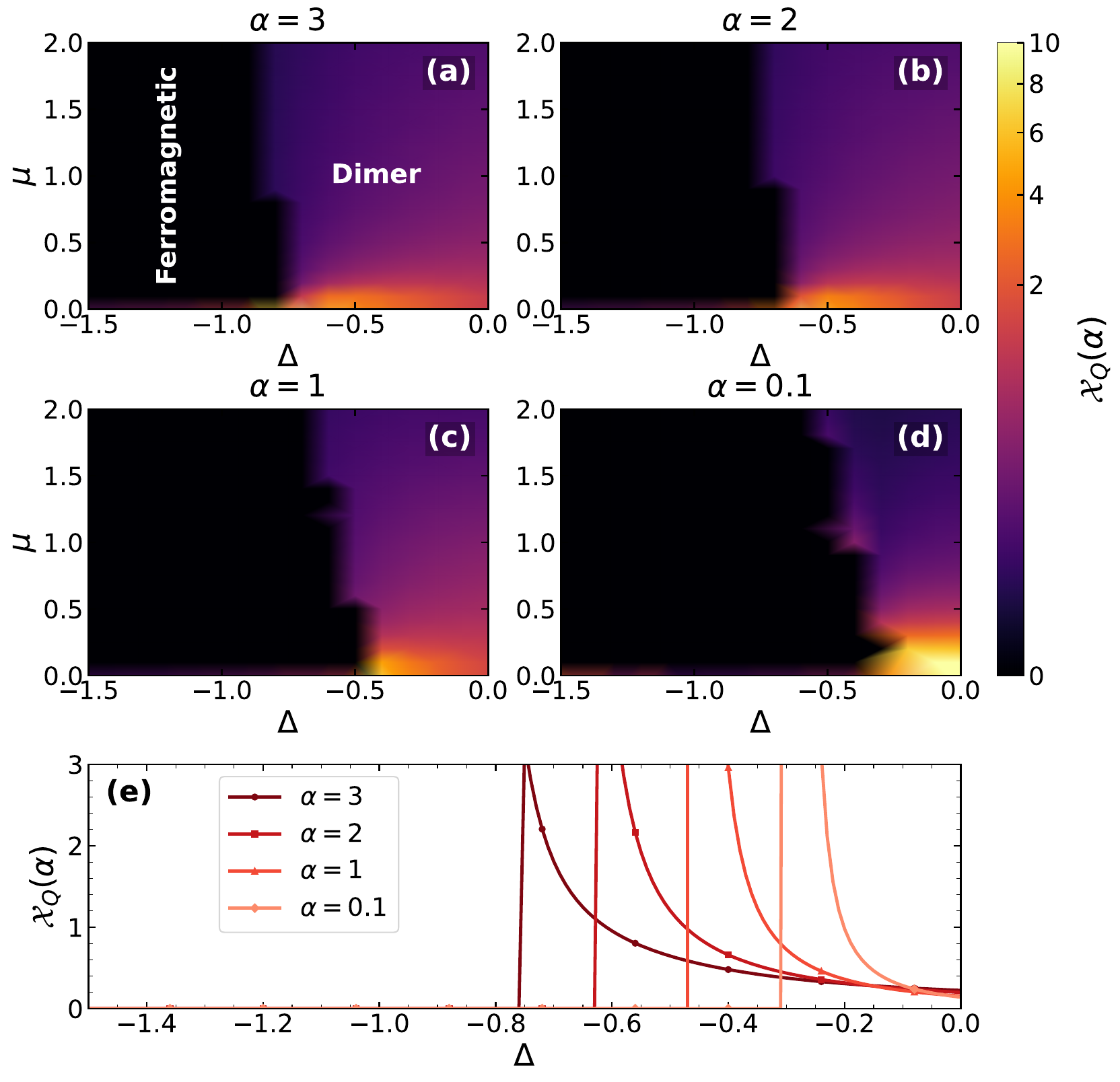}
    \caption{\textbf{Behavior of $\mathcal{X}_Q(\alpha)$ with $\mu$ and $\Delta$.}  In all the panels we plot fidelity susceptibility corresponding to different $\alpha$ as a function of $\mu$ and $\Delta$ for different long-range parameter $\alpha$. Here panel (a), (b), (c) and (d) correspond to $\alpha=3, 2, 1$, and $0.1$, respectively. The parameter $J_L$ is fixed to $1$. Panel (e) presents $\mathcal{X}_Q(\alpha)$ as a function of $\Delta$ for different $\alpha$ at $\mu=0.25$. The four curves are distinguished by sequential shades of red, as indicated in the legend. In all the plots 
    we consider $L=14$ and $J_L=1$.}
    \label{Fig_44}
\end{figure}

\subsubsection{Long-range effects on $\chi_Q(\alpha)$}
We study the behaviour of the fidelity susceptibility for tracking the rung-dimer boundary. We consider a small shift in $\alpha$, i.e., for the case when $\theta=\alpha$. $\chi_Q(\alpha)$ measures how strongly the ground state responds to a small change in the interaction profile of the leg exchange. 

Fig.~\ref{Fig_44} (a-d) shows $\mathcal{X}_Q(\alpha)$ in the $\mu$-$\Delta$ plane for $\alpha=3, 2, 1$, and $0.1$, respectively, for $L=14$. We can clearly notice two distinct regions: For $\Delta<\Delta_c(\mu)$, when the system is in the ferromagnetic phase, $\mathcal{X}_Q(\alpha)$ nearly vanishes, whereas  $\mathcal{X}_Q(\alpha)$ is finite for $\Delta>\Delta_c(\mu)$, i.e., when the system belongs to the rung-dimer phase. The boundary moves with the interaction range. As $\alpha$ decreases, $\Delta_c$ shifts toward higher or less negative values at every $\mu$. As a result, the ferromagnetic region grows, and the rung-dimer region shrinks.

Fig.~\ref{Fig_44}(e) shows a cut at $\mu=0.25$. For each $\alpha$, $\mathcal{X}_Q(\alpha)$ is zero up to $\Delta_c$ and jumps to a large value at $\Delta_c$. This is exactly the point where the, phase transition occures and also captured by GGM for the considered $\alpha$ at the same $\Delta$ value. The jump moves from $\Delta_c \sim 0.75$ for $\alpha=3$ to $\Delta_c \sim 0.3$ for $\alpha=0.1$. These results are with the understandings obtained from the studies of $\mathcal{O}_{\text{Dimer}}$ $G^{(2)}$. Beyond the transition point, $\mathcal{X}_Q(\alpha)$ decreases monotonically with increasing $\Delta$.

\subsubsection{Scaling of $\mathcal{X}_Q(\alpha)$ with system size}
Here, we investigate how the  fidelity susceptibility $\mathcal{X}_Q{(\alpha)}$ scales with the system size. The study is particularly done in the dimer phase by choosing the parameter $J_L=1$ and $\alpha=1$. In this regard, in  Fig.~\ref{Fig_7}(a), we have plotted  fidelity susceptibility corresponding to the parameter $\alpha$ for different system sizes considering $L=10, 12, 14, 16,$ and $18$. Each curve corresponds to a different $\alpha$ value, viz., $\alpha=0.01,0.1,0.5,1.0,1.5$, with the respective color and marker style given in the legend. The dashed lines are the fitted curves of the same color that correspond to the curves corresponding to the same color of marker. We do the linear fitting by the fitting function
\begin{equation}\label{13}
    \mathcal{X}_Q(\alpha)=mL+C.
\end{equation} 
From the fitting curve, one can note that as we decrease the value of $\alpha$, that is, increase the long-range strength, the slope increases. Further, for more detailed analysis, we plot the slope ($m$) with the long-range strength ($\alpha$) in Fig.~\ref{Fig_7}(b). One can note that with decreasing $\alpha$, the slope $m$ increases. To gain further insight into the dependence of $m$ on the long-range 
interaction parameter $\alpha$, we fit the numerical data using the 
exponential function $\tilde{A}e^{-\tilde{B}\alpha}$,
where the best-fit parameters are found to be $\tilde{A}=1.91$ and  $\tilde{B}=8.270$. Note that in Fig.~\ref{Fig_7} (b), we the numerical datas are denoted by blue dots and the fitted curve is denoted by red dashed line.

\begin{figure}[t!]
\includegraphics[width=8.8001cm, keepaspectratio]{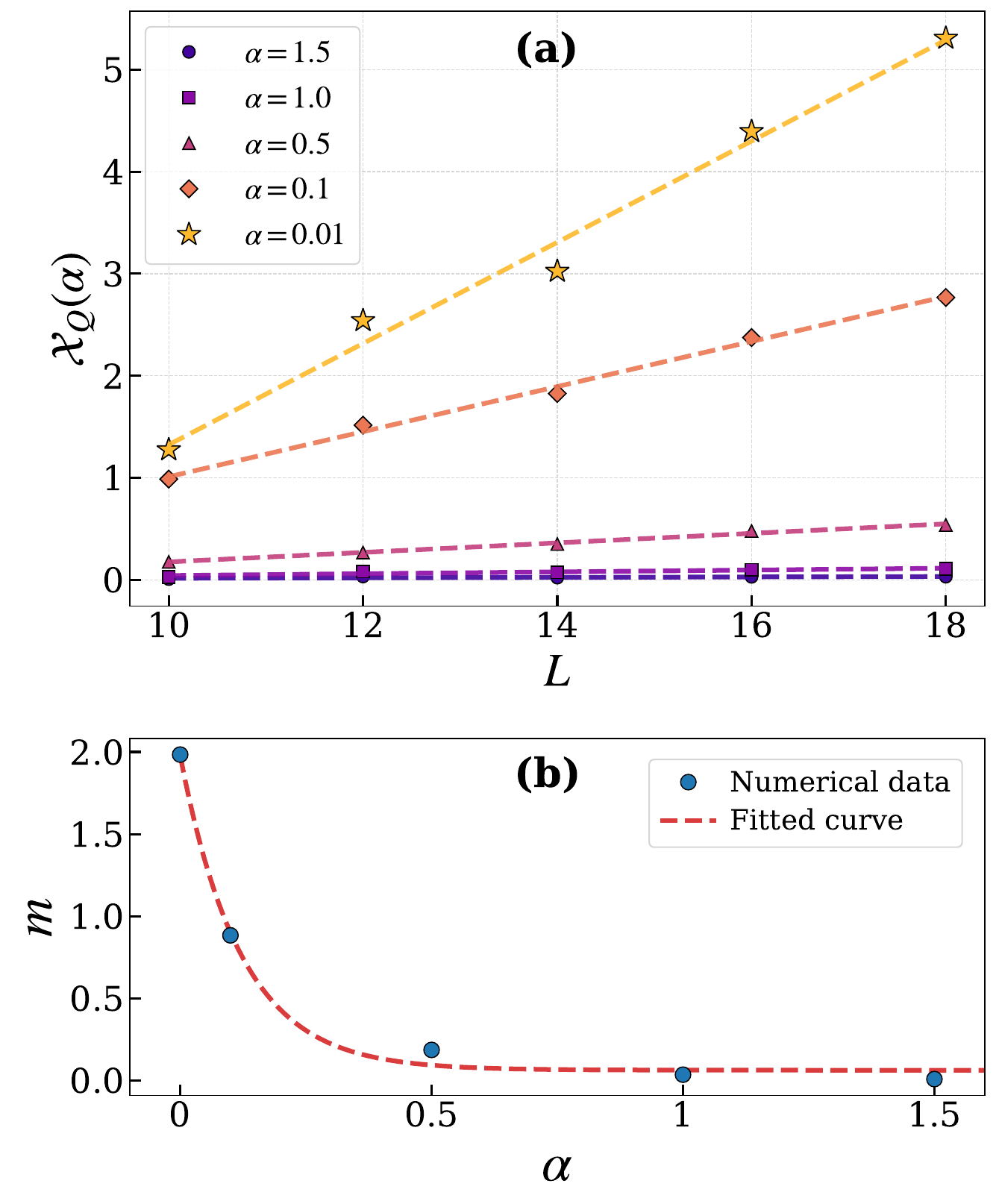}
    \caption{\textbf{Behaviour of $\mathcal{X}_Q(\alpha)$ with system-size $L$ for different $\alpha$.} 
{In panel (a), we plot $\mathcal{X}_Q(\alpha)$ as a function of $L$ for different values of $\alpha$, namely, $\alpha=1.5,1.0,0.5,0.1,0.01$. In panel (b), we plot the slope $m$ of the linear fit given in Eq.~\eqref{13} as a function of the long-range interaction parameter $\alpha$. The numerical data are denoted by blue dots, and the best-fit curve is given by a red dashed line.}   }
    \label{Fig_7}
\end{figure}
\section{Metrological advantage with long-range exchange}
\label{Sec4}
The sharp changes in $\mathcal{O}_{\text{Dimer}}$ and $G^{(2)}$ near the rung-dimer boundary motivate us to examine the sensitivity of the ground state to variations in the Hamiltonian parameters. The quantum critical sensors are a class of newly emerging sensing devices that exploit near-critical venerability of the wavefunction for the estimation of an unknown parameter with high precision. Thus, quantum criticality has been proposed as a resource for quantum sensing in short-ranged QMB system that supports various kinds of QPTs \cite{Agarwal_2025, ghosh2026, Montenegro_2025}.

Long-range interaction provides an additional route for controlling the near-critical sensitivity.  In the LMG systems with all-to-all interaction, criticality may be exploited to improve precision in the estimation of anisotropy \cite{Salvatori2014}. Quantum sensors with  quantum spin chains with power-law interactions have been proposed for magnetic field sensing \cite{PhysRevA.111.042628, Sahoo2026, Debnath2026PS}. Kitaev chain with power-law interaction has been investigated  for the critical sensing of chemical potential and the long-range interaction 
has been shown as a valuable resource for enhancing the sensitivity \cite{Niu2026}.

It is thus interesting to explore the additional effects due to the long-range nature of the leg-exchange in quantum sensing, and if that may offer added scaling advantage over the short-ranged systems. In the following we confine our interest to single-parameter estimation scenario, where except the parameter of interest, rest of the parameters are assumed to be exactly known. We then  
proceed to perform parameter estimation for two complementary situations: First, we estimate the parameter exchange anisotropy, $\Delta$, the information of which is encoded in the eigenstates, and next, it is followed by the estimation of the decay exponent, $\alpha$, itself. We examine if, tuning the range of leg-exchange from short- to long-range regime, long-range-induced enhanced sensitivity may be obtained from the ground state.

\subsection{Quantum Fisher information}
The Quantum Cram{\'e}r-Rao bound provides the ultimate bound that limits the estimation precision: $\delta \theta^2 \ge (M F_Q)^{-1}$, where $\delta \theta$ is the  uncertainty in estimating a parameter $\theta$, $M$ is the number of measurements, and $F_Q$ is the quantum Fisher information (QFI) \cite{Braunstein1994, Cramer1999}. Thus a higher QFI results in a lower uncertainty, implying that the performance of a sensing device can be quantified via QFI. 
As mentioned previously, or a pure state, the quantum Fisher information (QFI) is directly related 
to the fidelity susceptibility as ~\cite{Helstrom74, Braunstein1994, PARIS2009, Liu2019, Albarelli2020, Montenegro_2025, Agarwal_2025, ghosh2026} ,
\begin{equation}
    F_Q(\theta)=4\chi_Q(\theta).
    \label{eq:qfi_fidelity_relation}
\end{equation}
$F_Q$ quantifies the maximum information about \(\theta\) that can  be extracted from the parameter-dependent quantum state, independently of the measurement scheme.

The performance of many-body quantum sensor can be quantified the finite-size scaling of the QFI \cite{Agarwal_2025}: $F_Q \sim L^{\beta}$, where $\beta$ is the associated scaling exponent. The standard quantum limit (SQL) corresponds to $\beta=1$, while a quantum enhanced sensing is guaranteed if $\beta>1$. It is possible to obtain quantum enhanced scaling near criticality, as demonstrated across various types of QPTs \cite{Agarwal_2025, ghosh2026, 18jh-9zc4, Montenegro_2025, PhysRevA.109.L030601, Debnath2026, Invernizzi2008, Sarkar2022}. We investigate how the long-range exchange affects the finite-size scalings of the QFI. We discuss two separate estimation scenario, estimations of the decay exponent, $\alpha$, itself and the exchange anisotropy, $\Delta$, in the following by performing finite-size scaling analysis at the phase boundaries.


\subsection{Estimation of exchange anisotropy}
In this subsection, we investigate the behavior of the QFI corresponding to the anisotropic parameter $\Delta$ with the system size $L$ for different decay exponents. The inset of Fig.~\ref{Fig_66}(a) shows the variation of ground-state $F_Q(\Delta)$ when $\Delta$ is varied across the rung-dimer boundary at
fixed decay-exponent ($\alpha=3$) and $\mu=0.25$.  $F_Q(\Delta)$ exhibits a sharp peak near the finite-size crossover between the rung-dimer and ferromagnetic phases, and away from the crossover point, the value remains low. Note that as system sizes are increased, the shift in the peak is due to the shift in the finite size effect of shifting finite-size transition or crossover point at $\Delta_c$ for a fixed $\alpha$. This crossover point becomes the critical point in the thermodynamics limit. As $L$ increases, the QFI peak increases. Thus, on one hand QFI is a useful quantity for detecting the transition points, and it the same time, the enhanced QFI peaks with the system-size indicates, preparing the system near the transition point, the system size can be exploited for enhanced sensing of the parameter $\Delta$.

\begin{figure}[t!]
\includegraphics[width=\linewidth,
keepaspectratio]{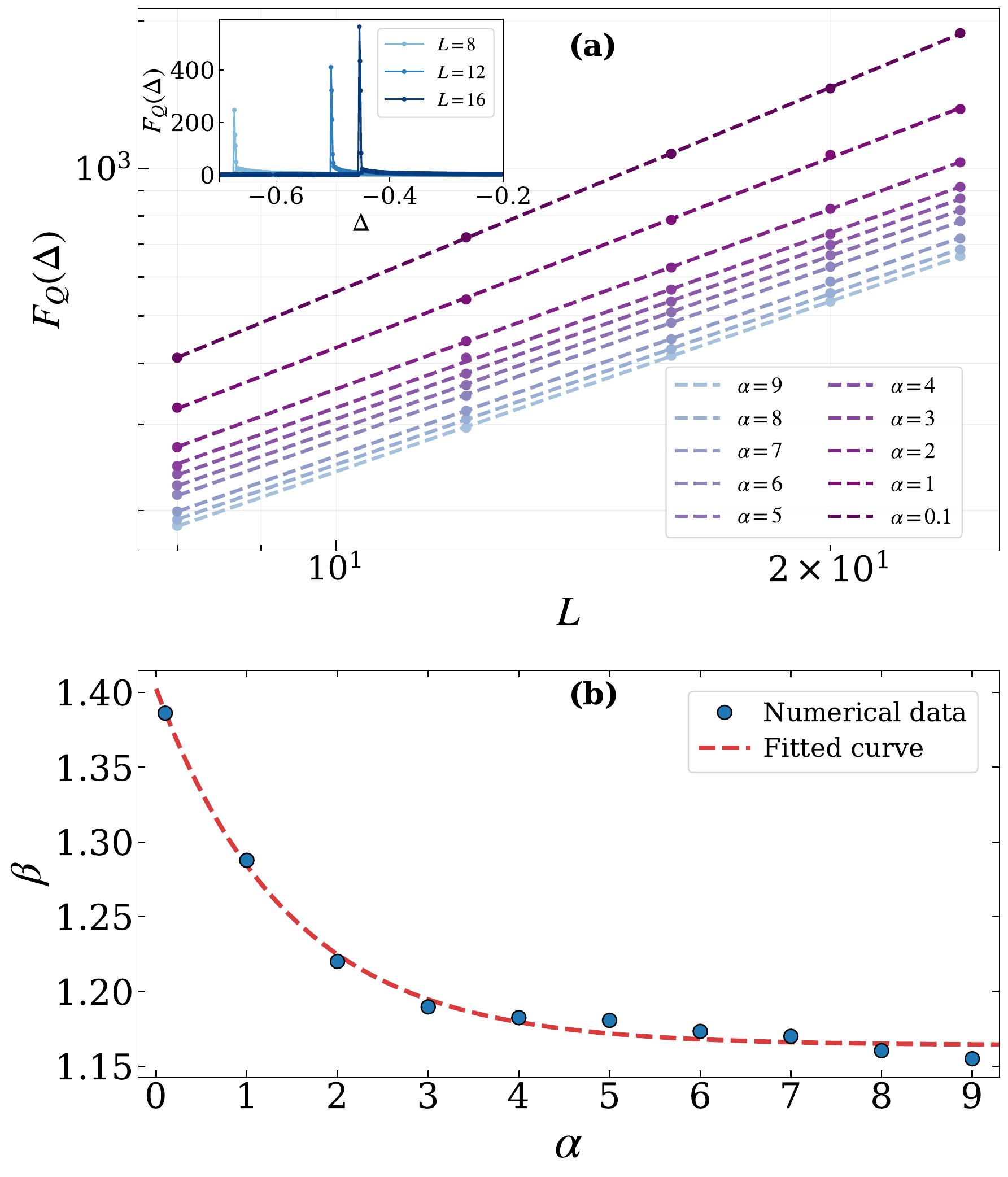}
    \caption{\textbf{Scaling of $F_Q(\Delta_c)$ with system size $L$ and for different long-range parameters.} In panel (a), we plot QFI evaluated at $\Delta_c$ ($F_Q(\Delta_c)$) with system size $L$ for different long-range parameter $\alpha=9,8,7,6,5,4,3,2,1,0.1$. In the inset, we plot $F_Q(\Delta)$ vs $\Delta$ plot for $L=8,12$ and $16$. The sharp high value of $F_Q(\Delta)$ arises exactly at the critical point. For both the plots, we considering the system size $L=8,12,16,20,24$. The parameter space we consider here is $J_L=1$, $J_R=0.25$. In panel (b) we plot $\beta$ vs $\alpha$ graph, which are denoted by blue dots. The corresponding fitted curve is denoted by the red dashed line.}
    \label{Fig_66}
\end{figure}
The main plot in Fig.~\ref{Fig_66} (a), we plot $F_Q(\Delta)$ at the transition point as function $L$ for fixed decay exponents selected from a wide range covering short- and long-range regimes for $\mu=0.25$. Both the horizontal and vertical axis are in log-scale. We perform the scaling analysis by considering the scaling function
\begin{equation}
    \log\left(F(\Delta)\right)=\beta \log L+C.
\end{equation}
}


From the Fig.~\ref{Fig_66} (b), we plot $\beta$ vs $\Delta$, where the numerical datas are denoted by blue dots. Further, we do scaling analysis and show that the $\beta$ scales as $ Ae^{-B\alpha}$, where $A=0.238$ and $B=0.683$. The fitted curve is dipicted by red dashed line. We note that $\beta>1$ indicating a scaling beyond SQL at the transition point for throughout the enire range of $\alpha$. Interestingly, the value of the scaling exponent $\beta \sim 1.39$, for $\alpha=0.1$, which corresponds to the long-range regime, in contrast to $\beta \sim 1.16$ for $\alpha=9$ that corresponds to the long-range regime. We find that the scaling exponent, $\beta$, increases monotonically as the long-range interaction increases, i.e., as $\alpha$ decreases, implying additional metrological advantage in the long-range parameter regime.

\section{conclusion}
\label{Sec5}
The stability of spin-singlets against competing exchange interactions arising within a many-body environment is an important question.  In this work, we investigate the XXZ model, focusing on how the long-range interaction parameter shifts the phase boundary of ground state between the ferromagnetic and dimer phases. We also explore the model’s utility for parameter estimation.

To characterize the shift in the phase boundary, we examine four quantities, namely the rung-dimer and the ferromagnetic order parameters, genuine multipartite entanglement, and fidelity susceptibility. All of these quantities indicate that stronger long-range interactions shift the phase boundary toward higher values of the anisotropy parameter present in the XXZ ladder, thereby extending the range of the ferromagnetic phase.

Furthermore, we carry out a detailed finite-size scaling analysis of the transition point, $\alpha_c$, to investigate its behavior as the system size increases. Our results reveal distinct scaling behaviors for odd and even system sizes, highlighting a pronounced odd-even dichotomy in the finite-size scaling properties of the transition point. 

Finally, we demonstrate the advantages of long-range interactions in parameter estimation. We investigate the estimation of the anisotropy parameter at the transition point between the ferromagnetic and dimer phases. Through scaling analysis, we show that the precision of parameter estimation surpasses the standard quantum limit. Furthermore, we demonstrate that increasing the range of interactions enhances the metrological advantage, as evidenced by a progressively steeper scaling of the QFI with system size. These findings highlight the additional benefits provided by the long-range interactions in the quantum critical sensor proposed in this work.

In summary, our results investigate the role of the interaction range in the stability of rung-singlets and show that the phase boundaries can be controlled by tuning the interaction range, along with the fact that metrological sensitivity can be enhanced in the long-range regime. In the future, it will be interesting to investigate the dynamical aspects by performing sudden quenching of the system parameters within the same phase or across the phase boundaries.

\acknowledgements
We acknowledge the HPC facility of HRI. We acknowledge computations performed using Armadillo~\cite{Sanderson2016, *Sanderson1} and ITensor~\cite{ITensor}.
U.S. acknowledges financial support from the Anusandhan National Research Foundation (ANRF), Government of India, under the Grant No. ANRF/ARG/2025/004617/PS.

\bibliography{ref}
\end{document}